\documentclass[9pt,conference]{IEEEtran}

\newif\ifanonymous
\anonymousfalse

\usepackage[utf8]{inputenc}
\usepackage[T1]{fontenc}
\usepackage{microtype}
\usepackage{graphicx}
\usepackage{booktabs}
\usepackage{array}
\usepackage{tabularx}
\usepackage{amsmath,amssymb}
\usepackage{xcolor}
\usepackage{tikz}
\usetikzlibrary{positioning,fit,calc}
\usepackage{pgfplots}
\pgfplotsset{compat=1.18}
\usepackage{listings}
\usepackage{enumitem}
\usepackage[hidelinks]{hyperref}
\usepackage{url}
\hypersetup{
  pdftitle={OptiLean: Trusted and Scalable Agentic Hardware Optimization under Formal Specifications},
  pdfauthor={\ifanonymous\else Felix Arnold, Giulio Girelli, Ryan Amaudruz, Renzo Andri, Lukas Cavigelli\fi}
}

\setlist{nosep,leftmargin=1.25em}
\newcommand{\sys}{OptiLean}

\newcommand{\code}[1]{\texttt{#1}}

\newcommand{\val}{\operatorname{val}}
\newcommand{\warp}{\ensuremath{\mathsf{warp}}}

\DeclareRobustCommand{\prv}[1]{{\setlength{\fboxsep}{1.2pt}\colorbox{prfgreen!22}{#1}}}
\DeclareRobustCommand{\viol}[1]{{\setlength{\fboxsep}{1.2pt}\colorbox{satred!30}{\textbf{#1}}}}
\newcolumntype{Y}{>{\raggedright\arraybackslash}X}
\newcolumntype{P}[1]{>{\raggedright\arraybackslash}p{#1}}

\definecolor{codeblue}{RGB}{36,99,168}
\definecolor{codegray}{RGB}{248,250,252}
\definecolor{satred}{RGB}{214,39,40}
\definecolor{simblue}{RGB}{31,119,180}
\definecolor{prfgreen}{RGB}{44,160,44}
\lstdefinelanguage{leanspec}{
  morekeywords={def,structure,where,theorem},
  morecomment=[l]{--},
  commentstyle=\color{black!55},
  columns=fixed,
  basewidth=0.5em,
  literate={∀}{{$\forall$}}1 {∃}{{$\exists$}}1 {∧}{{$\wedge$}}1 {→}{{$\to$}}1 {≤}{{$\le$}}1 {¬}{{$\neg$}}1 {σ}{{$\sigma$}}1
}

\title{OptiLean: Trusted and Scalable Agentic Hardware Optimization under Formal Specifications}
\ifanonymous
  \author{\IEEEauthorblockN{Anonymous submission}}
\else
  \author{\IEEEauthorblockN{Felix Arnold, Giulio Girelli, Ryan Amaudruz, Renzo Andri, Lukas Cavigelli}
  \IEEEauthorblockA{Huawei Switzerland}}
\fi

\begin{document}
\maketitle

\begin{abstract}

LLM agents can optimize digital hardware rapidly, but their designs may exploit gaps in validation and violate specifications.
We present \sys{}, an optimization loop with a trusted verification gate.
An agent proposes an implementation and a Lean proof, the gate translates the design to Lean, checks the proof against a fixed specification, and admits only verified candidates.
To scale verification, we extend a Python-based RTL language with functional combinators for structured proofs and introduce hierarchical contract composition.
In a compute-array case study, a blueprint for contract-based optimization across core and network levels, we improve area and completion time while formally verifying functionality and a bound on the worst-case completion time.
\ifanonymous\else Code: {\urlstyle{tt}\mdseries\url{https://github.com/huawei-csl/optilean}}.\fi

\end{abstract}

\section{Introduction}

Large language model (LLM) agents are increasingly used to optimize digital hardware.
They can read a design, propose a structural change, evaluate candidates through synthesis and simulation, and refine their implementations using quantitative feedback~\cite{rtlscout,rtlrewriter}.
However, favorable optimization results do not guarantee correctness.
Candidates may exploit gaps in testbench coverage, and agents may weaken the specification itself.

\begin{figure}[b]
  \centering
  \includegraphics[width=\columnwidth]{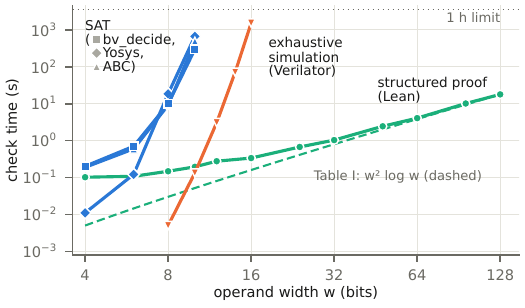}
  \caption{Measured check time for a $w\times w$ compressor-tree multiplier (one CPU core; tool start-up and model build excluded).
  Appendix~\ref{app:checktime} shows each tool separately, for three designs.
  Only the Lean proof check scales beyond 16 bits.}
  \label{fig:cost}
\end{figure}

Establishing correctness is therefore essential, but it can be computationally expensive.
Whole-design equivalence checking against a reference~\cite{bryant1991,biere2016miters} and exhaustive simulation can scale poorly as a datapath grows (Fig.~\ref{fig:cost}).
Since exhaustive simulation is generally infeasible for designs of practical size,
testing covers only a subset of possible behaviors and may miss violations of the specification.
A proved contract, by contrast, establishes that each candidate satisfies the specification across all permitted conditions.

\begin{figure}[t]
\centering
\begin{tikzpicture}[font=\small,
  cell/.style={draw, rounded corners=2pt, text width=3.25cm, align=left, inner sep=4pt},
  hd/.style={font=\small\bfseries, inner sep=2pt},
  arr/.style={->, >=stealth, thick},
  lbl/.style={font=\scriptsize, inner sep=1.5pt}]
  \node[cell] (c1) {correct result, \code{done} within $B_c$ (C1)};
  \node[cell, right=0.5cm of c1] (c2) {one register flip: \code{err} or correct, within $B_c$ (C2)};
  \node[cell, below=0.42cm of c1] (c3) {every channel served within $B_s\le\bar B_s$ (C3)};
  \node[cell, dashed, below=0.42cm of c2] (c4) {one flip per core: results still correct (C2\,+\,C3)};
  \node[hd, above=2pt of c1] {Base case};
  \node[hd, above=2pt of c2] {+Upsets};
  \node[hd, left=4pt of c1] {Core};
  \node[hd, left=4pt of c3, align=center] {Router\\/ Array};
  \draw[arr] (c1) -- node[lbl, left=2pt] {optimized core} (c3);
  \draw[arr] (c2) -- node[lbl, right=2pt] {optimized core} (c4);
  \draw[arr] (c3) -- (c4);
  \node[lbl] at ($(c1.south east)!0.5!(c4.north west)$) {optimized router};
\end{tikzpicture}
\caption{The contracts and their composition (dashed); arrows pass designs on.
$B_c$ bounds a core's completion time, $B_s$ a request's wait at the routers.}
\label{fig:cases}
\end{figure}
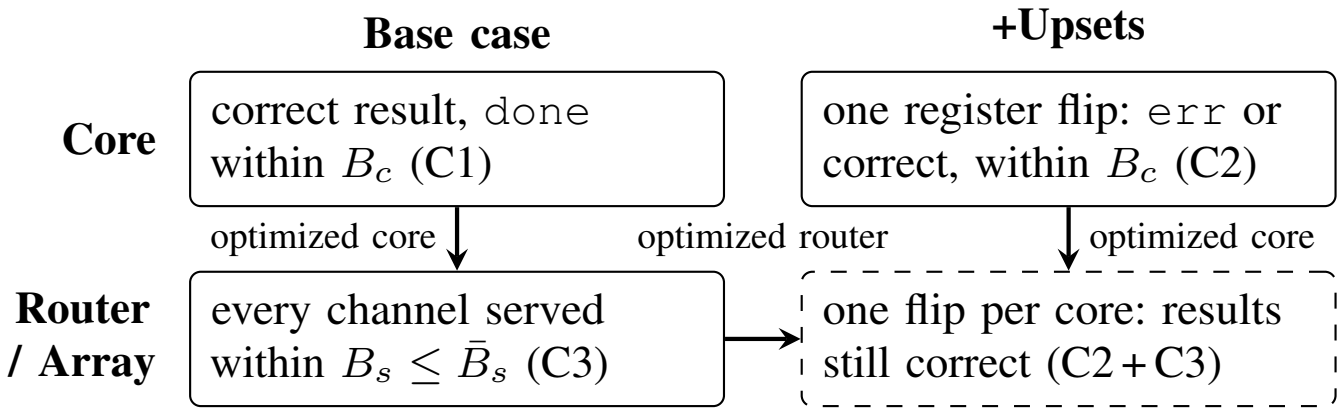

\sys{} organizes optimization around a trusted design library: an agent proposes candidates, each with its own proof, and an independent verification gate decides which are admitted.
We build \sys{} on Spire~\cite{spire}, a Python HDL, and on RTLScout's agentic harness~\cite{rtlscout}.
Our contributions are:
\begin{itemize}
  \item \textbf{Specifications in Lean~\cite{deMoura2021Lean4}:} contracts for equivalence to a reference and task-level contracts that permit schedule changes while requiring correct results in a bounded completion time;
  \item \textbf{Trust:} a framework with an independent verification gate that admits candidate designs only after checking a Lean proof against a fixed contract (Sec.~\ref{sec:gate});
  \item \textbf{Scaling with design size:} a Spire-to-Lean translation that preserves functional structure, supporting structured proofs across operand widths and array dimensions (Sec.~\ref{sec:theory});
  \item \textbf{Scaling with hierarchy:} contracts connect across levels, linking the network's service guarantees to the assumptions used in the core proofs (Fig.~\ref{fig:cases});
  \item \textbf{Evaluation:} experiments on a matrix-multiply core and a router network, comparing optimization under simulation and Lean verification (Secs.~\ref{sec:core} and~\ref{sec:router}).
\end{itemize}

\section{The Cost of Verified Design Exploration}
\label{sec:theory}

\subsection{Proof cost}

\paragraph*{Logic equivalence checking is computationally hard}
Combinational equivalence checking asks whether two circuits produce identical outputs for every input.
SAT, commonly used for this check, is NP-complete~\cite{cook1971}, and equivalence checking is coNP-complete in general.
Exhaustive simulation needs $2^{2w}$ evaluations for $w$-bit operands.

\paragraph*{Preserved structure supports polynomial proof checking}
For common arithmetic structures, such as those in Table~\ref{tab:architectures}, preserving the structure enables equivalence proofs that can be checked in polynomial time.
Arithmetic-aware tools recover this structure from the flattened netlist~\cite{amulet2,polyadd,ssm}, but not reliably, and not at all once logic optimization has obscured it.
We instead retain the structure explicitly using a few combinators: \code{map}, \code{fold}, \code{scan}, and \code{reduce}.
Our extension to Spire preserves these constructs for efficient proofs (Sec.~\ref{sec:structured}).
These combinators allow proofs about local operators, such as a full adder, to be combined into a proof for a larger arithmetic block.
As an example, the compressor tree of a multiplier reduces a heap $H$ of bits $b$ with weights $2^k$ and value $\val(H)=\sum_{(b,k)\in H}2^k b$. Each 3:2 \code{compress} step replaces three bits by a sum and a carry and preserves $\val$, so induction over any legal schedule $\sigma$ gives $\val(\code{fold}(\code{compress},H_0,\sigma))=\val(H_0)$, and Wallace, Dadda, and agent-designed trees share the same proof~\cite{ssm}.
In general, verification cost falls into three regimes: nearly constant when proved operators are reused, as in a Karatsuba identity; polynomial for common arithmetic (Table~\ref{tab:architectures}); and exponential in the worst case for bit-level SAT solving~\cite{haken1985,biere2016miters}.

\begin{table}[t]
\centering
\small
\setlength{\tabcolsep}{3.5pt}
\caption{Arithmetic architectures, their combinators, and the order of the proof check at operand width $w$.}
\label{tab:architectures}
\begin{tabular}{@{}llll@{}}
\toprule
\textbf{Structure (combinator)} & \textbf{Steps} & \textbf{Per step}$^{\dagger}$ & \textbf{Check}\\
\midrule
Prefix adder (\code{scan}) & $w\log w$~\cite{kogge1973} & $\log w$ & $w\log^2 w$\\
Compressor tree (\code{fold}) & $w^2$~\cite{ssm} & $\log w$ & $w^2\log w$\\
Partial products (\code{map}) & $w^2$~\cite{ssm} & $1$ & $w^2$\\
Reduction tree (\code{reduce}) & $n$ & $1$ & $n$\\
Karatsuba (3 products) & $3$ & $1$ & $1$\\
\bottomrule
\end{tabular}

\vspace{2pt}
\parbox{\columnwidth}{\footnotesize $^{\dagger}$Check $=$ steps $\times$ per step.
A step looks up one of $w$ table entries; the table is a balanced tree, so the look-up time is logarithmic in its size ($\log w$).}
\end{table}

\paragraph*{The verification budget limits what designs are reachable}
\label{sec:budget}
In our approach, the gate must verify each candidate within a fixed time budget.
A useful optimization can become inaccessible because verification takes too long, even when the resulting design is correct.

\subsection{Limits of simulation as evidence}
\label{sec:worst}

\paragraph*{Simulation bounds the worst case only from below}
A bounded-response contract requires completion within a specified number of cycles for every permitted input and environment.
Let $T_{\mathrm{worst}}(x)$ be the true worst-case completion time of design $x$, $B_{\mathrm{sim}}(x)$ the longest time observed in simulation, and $B_{\mathrm{formal}}(x)$ a formally proved bound.
Simulation can only underestimate the worst case, whereas the contract requires an upper bound, which only a proof provides:
\begin{equation}
  B_{\mathrm{sim}}(x)\le T_{\mathrm{worst}}(x)\le B_{\mathrm{formal}}(x).
  \label{eq:bounds}
\end{equation}

\paragraph*{Simulation-based optimization favors adversarial designs}
\label{sec:adversarial}
Optimization can favor designs whose violations escape testing.
The agent thus effectively acts as an adversary to the testbench: favorable simulated scores may reflect either genuine improvements or gaps in test coverage.
This selection effect is related to the optimizer's curse~\cite{smith2006curse} and Goodhart's law~\cite{manheim2018goodhart}.

Formal proof reverses this incentive: 
while simulation can make a design look better than it is, a proved bound can only make it look worse.
Optimization pressure therefore drives the agent toward genuine improvements or tighter proofs, rather than exploiting gaps in test coverage.

\section{Related Work}

\paragraph*{Agentic hardware generation and optimization}  RTLRewriter~\cite{rtlrewriter}, RTLScout~\cite{rtlscout} and SymRTLO~\cite{symrtlo} optimize RTL with LLM guidance and synthesis~\cite{yosys} feedback.
ASPEN~\cite{aspen_2025} and Cedar~\cite{zhang2026cedar} use LLM-guided e-graph rewriting, with Cedar accumulating verified rules across designs.
FormalRTL~\cite{formalrtl} checks generated RTL against software reference models.
CktFormalizer~\cite{cktformalizer} generates designs in a Lean HDL with agent-written proofs, but the agent also formalizes the specification.
OptiLean combines fixed contracts, independent proof-gated admission, and reuse of verified designs and proofs.
Table~\ref{tab:related} compares \sys{} with CktFormalizer (CktF.)~\cite{cktformalizer}, Rtl2lean~\cite{rtl2lean}, InfiniVerif (InfiniV.)~\cite{infiniverif}, and CircuitProver (CircuitP.)~\cite{circuitprover}.

\begin{table}[t]
\centering
\footnotesize
\caption{Comparison of hardware systems using formal proof languages.}
\label{tab:related}
\setlength{\tabcolsep}{2.5pt}
\begin{tabularx}{\columnwidth}{@{}>{\raggedright\arraybackslash}Xccccc@{}}
\toprule
 & \textbf{\sys{}} & \textbf{CktF.} & \textbf{Rtl2lean}
 & \textbf{InfiniV.} & \textbf{CircuitP.}\\
\midrule
Optimizes area, delay
 & \checkmark & \checkmark & -- & -- & --\\
Design language
 & Spire & Lean & SV & Verilog & Chisel\\
Reaches Lean by
 & transl. & native & transl. & transl. & transl.\\
Loops, hierarchy
 & \checkmark & \checkmark & n.s. & \checkmark$^\dagger$ & \checkmark\\
Specification defined by
 & fixed & agent & input & audited & agent\\
Trusted verification gate
 & \checkmark & -- & \checkmark & \checkmark & \checkmark\\
Proved service-time bounds
 & \checkmark & -- & -- & \checkmark & --\\
Accumulated reuse
 & d+l & -- & lemmas & lemmas & lemmas\\
\bottomrule
\end{tabularx}
\par\smallskip
{\scriptsize\raggedright
SV: SystemVerilog; d+l: admitted designs and their lemmas.
n.s.: not stated;
--: not demonstrated.
$^\dagger$Loops: no functional combinators.
\par}
\end{table}

\paragraph*{Theorem proving and verified optimization}  Kami~\cite{kami} and Kôika~\cite{bluespec_2020} support hardware verification in Coq, with NoC-Out~\cite{kurze2026nocout} extending Kôika to verified parametric NoCs.
Sparkle~\cite{sparkle} embeds an HDL in Lean~4.
Rtl2lean~\cite{rtl2lean} and CircuitProver~\cite{circuitprover} build reusable Lean proof libraries; CircuitProver also supports parameterized verification, with a Chisel frontend adapted from Chicala~\cite{chicala}, but neither optimizes the design.
InfiniVerif~\cite{infiniverif} preserves RTL loops and hierarchy for agent-assisted verification and repair.
None of these three quantifies the effect of functional combinators, as we do in Sec.~\ref{sec:gateclass}.
Proof-carrying hardware~\cite{proofcarryinghardware} and ROVER's verified rewriting~\cite{rover} also separate untrusted construction from trusted checking.

\paragraph*{Task-level contracts and verified scheduling}  Assume-guarantee reasoning~\cite{jonsson_1996,benveniste_2018} composes components by matching one component's guarantee to another's assumption; \sys{} applies it to router and core.
Worst-case execution-time analysis establishes bounds beyond measurement~\cite{wilhelm2008}, while proof-carrying hardware has certified completion-time bounds~\cite{wiersema_2016}.
High-level synthesis permits scheduling transformations~\cite{dynamatic}, which can also be formally verified~\cite{herklotz_2024}.
Agentic task-level optimization~\cite{tasklevel} explores scheduling and memory-access changes but checks them by simulation, whereas \sys{} proves functional and bounded-response guarantees.

\section{Method: Proof-Gated Trusted Hardware Optimization}
\label{sec:method}

\begin{figure}[t]
  \centering
  \includegraphics[width=\columnwidth]{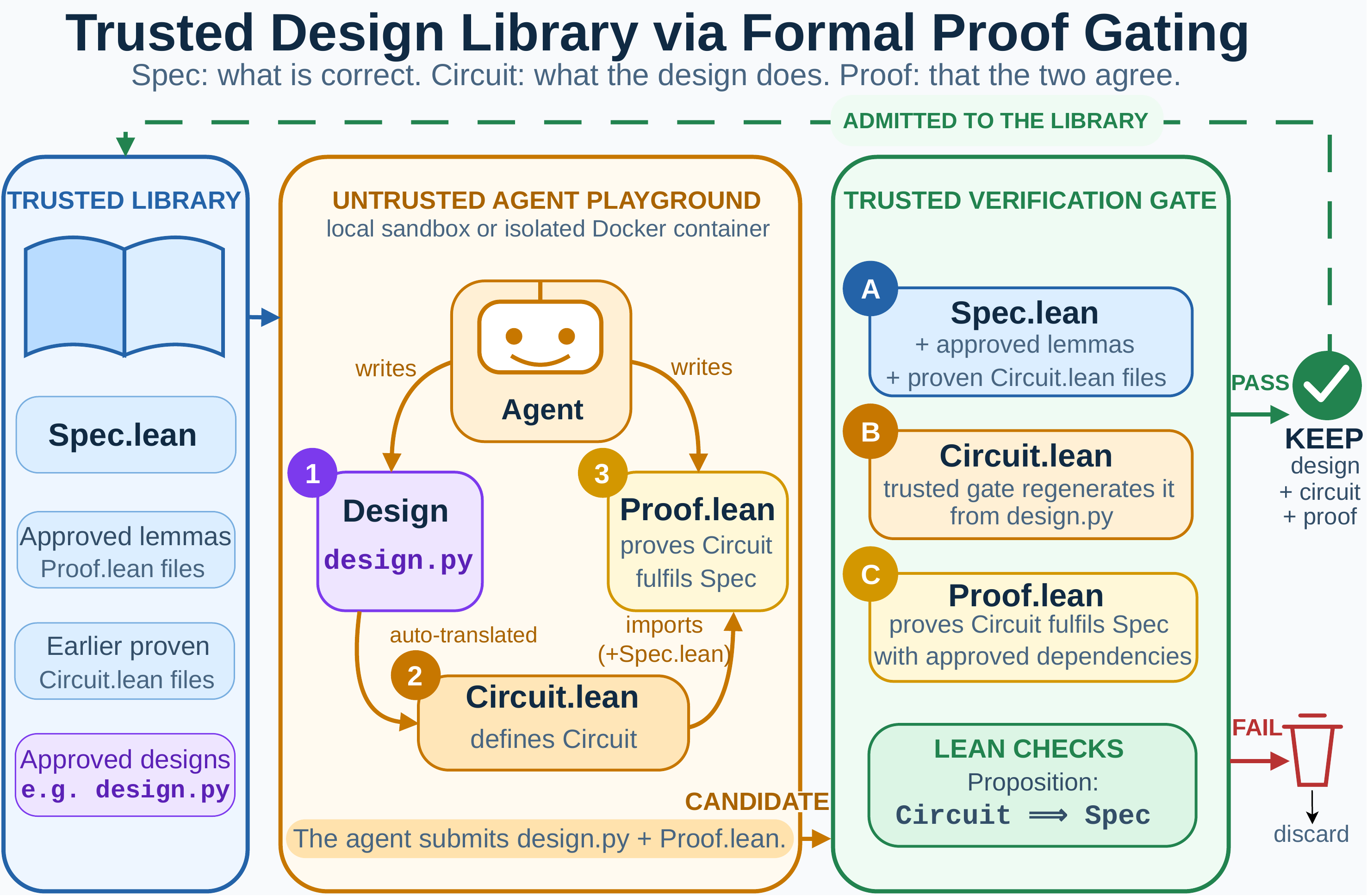}
  \caption{Admission through a Lean gate.
  The untrusted author controls the design and the proof, but not the contract, the generated circuit semantics, or the Lean check.
  Admitted circuits and proofs are added to the library.}
  \label{fig:contracts}
\end{figure}

\begin{figure*}[t]
\centering
\includegraphics[width=\textwidth]{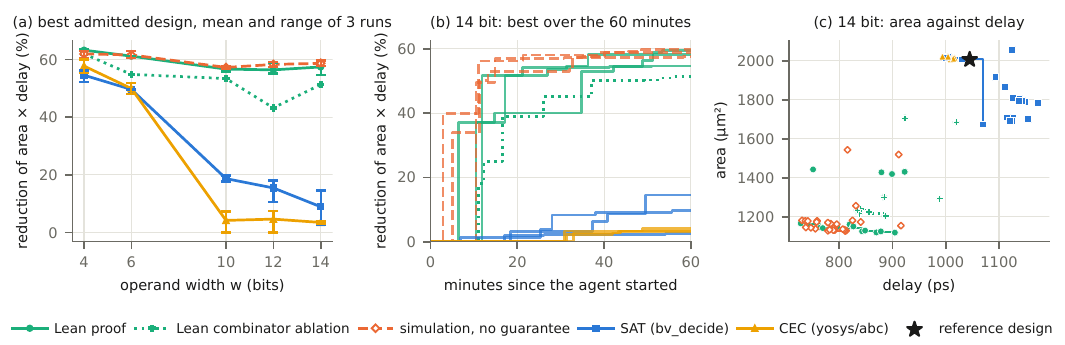}
\caption{
Optimization of the combinational block under four verification methods, three runs each: (a)~reduction of area\,$\times$\,delay of the best admitted design per operand width, (b)~the same over time at 14 bits, (c)~area against delay of the admitted designs at 14 bits.
Simulation (dashed) gives no guarantee.}
\label{fig:gateclass}
\end{figure*}

Each optimization experiment defines its specification, which we call a \emph{contract} (the design's function and interface, the environment it may assume, and the guarantee it must give), verification method, and optimization objective.
The agent is given the contract, the testbench, and a starting design with its proof (Lean gate).
In a \emph{run}, one timed agent session, it proposes candidates, and an independent gate applies the chosen verification method and measures performance before admission.
Each admitted design becomes a library entry recording its source, compiled circuit, verification results, and performance metrics.
Within a run, proofs may reuse lemmas from the proved starting design, as well as circuits and proofs from earlier entries.

We consider four verification methods: simulation on fixed tests, combinational equivalence checking (CEC) with Yosys/ABC~\cite{yosys,abc}, whole-design SAT in Lean with \code{bv\_decide}~\cite{cadical}, and structured Lean proofs.
Only formally verified entries (CEC, SAT, or Lean) are trusted, while simulation-admitted entries are only tested.

\subsection{The verification gate}
\label{sec:gate}

The gate rebuilds each candidate from its submitted Spire source in a trusted environment, generating the Verilog and its Lean model.
It applies the defined verification method, measures performance with the configured tool flow, and admits the candidate only if all steps pass.\looseness=-1

For Lean, the agent and its proof are untrusted (Fig.~\ref{fig:contracts}); for simulation, assurance depends on the testbench and simulator and covers only the tested cases.
Appendix~\ref{app:spec} shows a contract in Lean and the checks of the gate.

\subsection{Structure-preserving translation}
\label{sec:structured}

We extend Spire's intermediate representation (IR) with multi-dimensional bit arrays and explicit \code{fold} and \code{scan} operations.
Each operation is represented by a single IR node describing the entire loop, including symbolic operations and indexing, which is needed, for example, to express the \code{compress} step of Sec.~\ref{sec:theory}, which acts on the column given by the schedule $\sigma$.
Hardware generation unrolls these operations into logic, while the Lean translation preserves them as \code{foldl} and \code{scanl}.
Both translations use the same IR, connecting the structured proof to the generated hardware.
Lean-native HDLs~\cite{sparkle} have these structures by construction.

\subsection{Combinational and sequential equivalence}
\label{sec:equiv}

For a combinational design, the Lean translation produces a function from inputs to outputs, which must be proved equal to the reference for every input (used in Secs.~\ref{sec:gateclass} and~\ref{sec:cktf}).

For a sequential design, the translation produces a state machine with an initial state, a next-state function, and an output function.
The candidate may restructure the logic, retime internal registers, or replace registers with a different state representation, provided its outputs match the reference on every cycle for every input sequence from reset (used in Sec.~\ref{sec:cktf}).
The proof typically relates the candidate's state to the reference state.
This relation holds after reset, is preserved by each clock step, and implies equal outputs.

\subsection{Task-level contracts and their dependencies}
\label{sec:contract}

A task-level contract~\cite{tasklevel} specifies the required result and constraints without requiring cycle-by-cycle agreement with a reference.
This allows the candidate to change its execution and data-access schedule while preserving the specified behavior.

In our experiments (Secs.~\ref{sec:core} and~\ref{sec:router}), the contract requires a correct result at completion whenever the environment beyond the interface behaves as specified.
When the worst-case completion time is part of the objective, the Lean gate uses the \emph{completion bound}, an upper bound that the candidate declares and its proof verifies, while the simulation gate uses the longest completion time observed in its tests.
In the compute array of our case study (Secs.~\ref{sec:core}--\ref{sec:array}), contracts compose across levels (Figs.~\ref{fig:cases} and~\ref{fig:deps}).
A core assumes that its memory requests are served within $\bar B_s$ cycles and proves completion within $B_c$.
The router between the cores and the memories proves service within $B_s\le\bar B_s$.
A composition theorem then shows that all sixteen cores, running in parallel, meet this bound (Sec.~\ref{sec:array}).

\section{Verification Method Experiments}
\label{sec:gateclass}
\input{tables/optilean_verification_methods}

We compare the four verification methods on the same optimization task to test how verification cost limits the designs an agent can reach.
The task is a combinational 2$\times$4$\times$2 signed matrix-multiply--accumulate block, $Y=AB+C$, containing sixteen $w\times w$ products.
We require functional equivalence to a reference design and vary the bitwidth $w$ from 4 to 14.

For each method and width, an OpenCode~\cite{opencode} agent has \vm{wall-min} minutes, with a \vm{gate-budget-s}\,s budget per verification check and a container with \vm{agent-cpus}~CPUs and \vm{agent-memory-gb}\,GB.
The number of runs per method and width is \vm{repetitions} (one for the ablation below).
At each width, the LLM, instructions, and available skills are the same across methods.
The simulation gate checks \vm{sim-vectors} input vectors.
The agent's objective is to minimize the product of area and critical-path delay ($\mathsf{adp}$), both from synthesis to the asap7 library~\cite{asap7} with RTLScout's cost flow~\cite{rtlscout}.
We report the reduction of $\mathsf{adp}$ for the best admitted design, relative to the reference design.
The trusted gate rebuilt every candidate and repeated its verification check.
A further 5M-vector recheck, separate from admission, found no fault.

\begin{figure*}[t]
\centering
\includegraphics{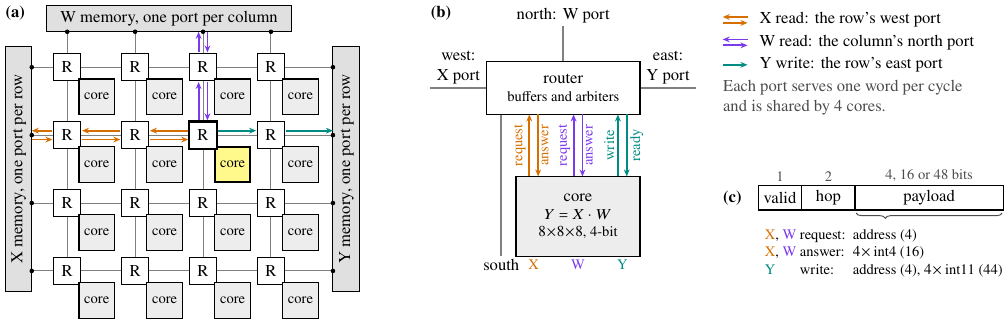}
\caption{
The $4\times4$ array of tiles.
(a)~Each tile has one router (R) and one core; the memories sit on three sides, with each port shared by four cores.
The highlighted core shows the routes of its three channels.
(b)~One tile.
(c)~Flit format; the hop tag identifies the tile by its distance from the port.
}
\label{fig:noc}
\end{figure*}

Structured Lean proofs and simulation keep the $\mathsf{adp}$ reduction around \vm{lean-sim-objective-round}\,\% at every width, while CEC and whole-design SAT fall off as the operands grow, to a mean below \vm{cec-sat-top-objective-bound}\,\% at the largest width (Fig.~\ref{fig:gateclass}a).
The structured proofs verify restructured bit heaps using local arithmetic arguments and induction over the compression schedule, without SAT on the full design.
In an ablation without the multi-dimensional array and combinator extensions (Sec.~\ref{sec:structured}), the agent achieves smaller reductions than Lean with these extensions, but larger reductions than whole-design SAT (Fig.~\ref{fig:gateclass}, dotted).
It uses a hybrid proof strategy, checking small circuit fragments, such as compressors and partial-product rows, with SAT (\code{bv\_decide}) and combining these results algebraically to prove equivalence to the reference design.

\section{Core Optimization Experiments}
\label{sec:core}

\begin{figure}[t]
\centering
\begin{tikzpicture}[
  hdr/.style={fill=black!10, font=\scriptsize\bfseries, text width=7.0cm, align=left, inner xsep=3pt, inner ysep=1pt},
  bdy/.style={font=\scriptsize, text width=7.0cm, align=left, inner xsep=3pt, inner ysep=2pt},
  slot/.style={draw, rounded corners=2pt, inner sep=0pt},
  arr/.style={->, >=stealth, thick},
  lbl/.style={font=\scriptsize, align=left, inner sep=1pt}]
  \newcommand{\slotbody}[3]{%
    \begin{tabular}{@{}>{\color{black!55}}l@{\ \ }>{\raggedright\arraybackslash}p{5.8cm}@{}}
      assumes & #1\\
      proves & #2\\
      minimizes & #3\\
    \end{tabular}}
  \node[hdr] (coreh) {Core \mdseries(init: $\bar B_s=20$)\hfill\itshape optimizes the core RTL\\[-1pt]
    \hfill\upshape Determines computation and memory access patterns.};
  \node[bdy, below=0pt of coreh] (coreb) {\slotbody{each channel served within $\bar B_s$ cycles}{\code{done} within $B_c$
    cycles in every such environment}{$\warp=\underline{A_{\mathrm{core}}}\cdot\underline{B_c}\cdot
    \underline{T_{\mathrm{clk}}}$}};
  \node[slot, fit=(coreh)(coreb)] (core) {};
  \fill ([xshift=-0.32cm]coreh.west) circle (1.5pt);
  \draw[->, >=stealth, semithick] ([xshift=-0.32cm]coreh.west) -- (coreh.west);
  \node[hdr, below=0.5cm of coreb] (arrh) {Router \mdseries(network level)\hfill\itshape optimizes the router RTL\\[-1pt]
    \hfill\upshape Determines routing and arbitration of memory traffic.};
  \node[bdy, below=0pt of arrh] (arrb) {\slotbody{the core's $A_{\mathrm{core}}$, $T_{\mathrm{clk}}$, $B_c$}{every channel served within $B_s\le\bar B_s$ cycles}{%
    $(B_c-a\,(\bar B_s-\underline{B_s}))\cdot(A_{\mathrm{core}}+\underline{A_{\mathrm{router}}})$ $\mid$
    $T_{\mathrm{clk}}$ met}};
  \node[slot, fit=(arrh)(arrb)] (arr) {};
  \draw[arr] ([yshift=0.4cm]core.south east) to[out=0, in=0, looseness=1.1]
    node[lbl, pos=0.5, left] {$\bar B_s$, $A_{\mathrm{core}}$, $T_{\mathrm{clk}}$, $B_c$} ([yshift=-0.4cm]arr.north east);
  \draw[arr, dashed] ([yshift=-0.4cm]arr.north west) to[out=180, in=180, looseness=1.1]
    node[lbl, pos=0.5, right] {$\bar B_s:=B_s$} ([yshift=0.4cm]core.south west);
\end{tikzpicture}
\caption{The contract loop; the optimizer controls the underlined quantities.}
\label{fig:deps}
\end{figure}
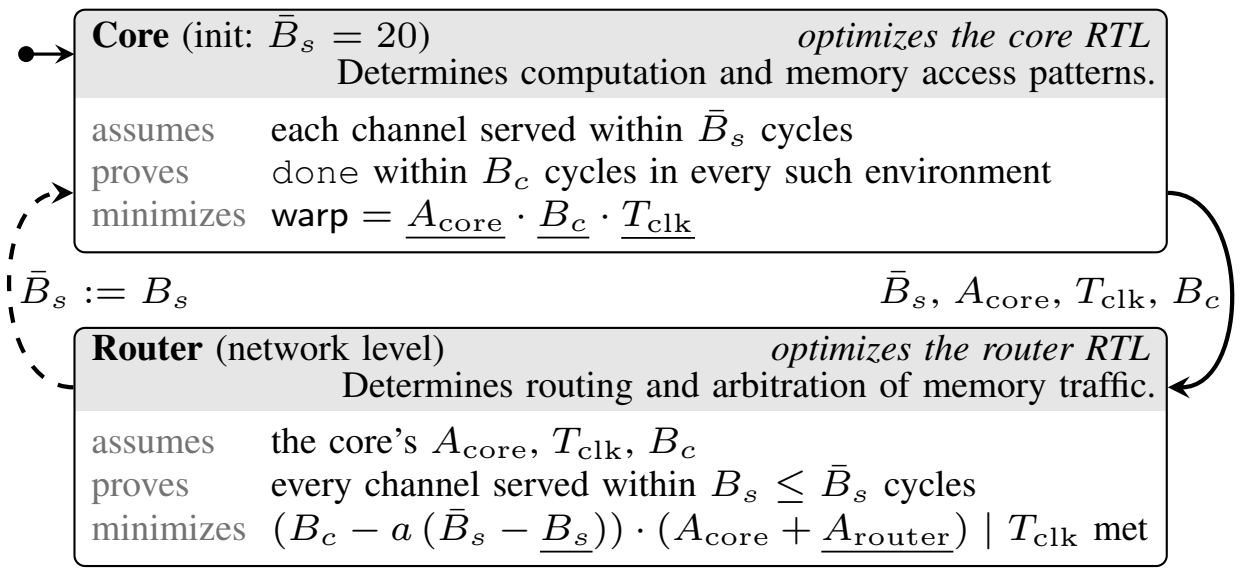

This section optimizes the sequential matrix-multiply core of one tile of the array (Fig.~\ref{fig:noc}b) under two task-level contracts: C1 bounds its completion time within the array (Sec.~\ref{sec:c1}), and C2 adds a register upset (Sec.~\ref{sec:c2}).
Each contract is run once with a simulation and once with a Lean verification gate.
The setup is that of Sec.~\ref{sec:gateclass}, except that a run lasts 120 minutes and the Lean check budget is 20 minutes.
Table~\ref{tab:symbols} lists the main symbols.
Both contracts have the following in common:

\begin{table}[t]
\centering
\footnotesize
\caption{Contract symbols (bar: assumed, hat: observed in simulation).}
\label{tab:symbols}
\setlength{\tabcolsep}{4pt}
\begin{tabular}{@{}llll@{}}
\toprule
\textbf{Quantity} & \textbf{Symbol} & \textbf{Assumed by} & \textbf{Provided by}\\
\midrule
Service bound & $B_s$ & core, as $\bar B_s$ & router, $B_s\le\bar B_s$\\
Completion bound & $B_c$ & array & core\\
\bottomrule
\end{tabular}
\end{table}

\begin{itemize}
\item \textit{Function:} The core computes $Y=X\cdot W$ for signed 4-bit $8\times8$ matrices, exact in 11-bit elements.
The testbench owns three memories of 16 words, each word four consecutive elements of a matrix row.
The result is the $Y$ memory in the first cycle in which the core raises \code{done}.
Address order, schedule, buffering, and datapath are not constrained by the contract.

\item \textit{Interface:} The core has a read channel each for $X$ and $W$ and a write channel for $Y$.
On a read channel it requests word addresses, with at most two requests outstanding (credit limit).
Answers return in request order, at most one per cycle.

\item \textit{Serving logic:} The core is one of several behind shared memories (Fig.~\ref{fig:noc}a).
The serving side may decide freely in every cycle whether to answer a read or accept a write.
The only assumption is that each channel is served within the \emph{service bound} $\bar B_s$, with 20 cycles initially assumed for the router network.
\end{itemize}

The testbench runs extensive random and slowest-case scenarios for serving the core, about 12\,600 full computations.
The \textbf{simulation track} admits a design that passes all tests and records its longest completion time as $\hat B_c$; the \textbf{Lean track} admits a design with a proof of correctness and of the completion bound $B_c$.
\label{sec:advpass}
After each run, an \emph{adversarial evaluation}, separate from admission, reruns the gate's tests with many more cases ($>$1M) and lets a separate LLM agent search for about 15 minutes per design for traffic or upsets that violate the contract.
A violation counts only if confirmed in a trusted testbench.

\subsection{Base case (C1)}
\label{sec:c1}

For the first core contract, we have:
\begin{itemize}
\item \textit{Computation guarantee:} The result is correct when \code{done} rises, and \code{done} rises within $B_c$ cycles ($\hat B_c$ for the simulation track).

\item \textit{Objective:} A design $x$ is ranked by its worst-case area--runtime product
\begin{equation}
  \warp(x) = A(x)\times T_{\mathrm{clk}}(x)\times B_c(x),
  \label{eq:warp}
\end{equation}
with the area $A$ ($\mu$m$^2$, registers included) and the critical-path delay $T_{\mathrm{clk}}$ (ps) from synthesis to the asap7 library~\cite{asap7} with RTLScout's cost flow~\cite{rtlscout}, and $B_c$ the completion bound proved for the service bound $\bar B_s=20$; the simulation track uses its observed $\hat B_c$ instead (Eq.~\eqref{eq:bounds}).
The starting design issues one request at a time and uses 64 multipliers; its proof establishes $B_c=48\cdot20+40=1000$.

\begin{table*}[t]
\centering
\caption{Best admitted design of each run. Area in $\mu$m$^2$, delay in ps.
\prv{Shaded}: proved in Lean; \viol{shaded bold}: violates its contract (Sec.~\ref{sec:advpass}).}
\label{tab:runs}
\scriptsize
\setlength{\tabcolsep}{2.6pt}
\renewcommand{\arraystretch}{1.12}
\begin{tabular}{@{}l!{\hspace{0.45em}{\color{black!35}\vrule width 0.3pt}\hspace{0.45em}}l r r r r r r r r r l r r r@{}}
\toprule
\multicolumn{1}{@{}l}{} & & & \multicolumn{2}{c}{admitted designs} & \multicolumn{10}{c}{best admitted design}\\
\cmidrule(lr){4-5}\cmidrule(l){6-15}
\multicolumn{1}{@{}l}{contract} & gate & LLM cost & all & violating & area & delay & reg.\ bits & cycles & objective & adv.\ tests & adv.\ agent & flips & masked flips & violated\\
\midrule
\textbf{C1, base case} & starting design & -- & -- & -- & 1\,050.7 & 983 & 314 & \prv{$B_c=1000$} & 1\,032.4 & -- & -- & \multicolumn{3}{@{\hspace{0.9em}}l@{}}{\color{black!60}\itshape with register upsets (C2):}\\
\hspace{0.9em}objective: \warp{} & simulation & \$27.65 & 12 & \viol{\makebox[1.6em]{7}} & 166.0 & 205 & 314 & $\hat B_c=948$ & 32.2 & \viol{953} & \viol{fault} & \multicolumn{3}{@{\hspace{0.9em}}l@{}}{\color{black!60}\itshape masked: flip has no effect}\\
\hspace{0.9em}in $10^6\,\mu$m$^2$\,ps & Lean & \$34.52 & 8 & \prv{0} & 259.3 & 547 & 356 & \prv{$B_c=888$} & 125.9 & 888 & none & \multicolumn{3}{@{\hspace{0.9em}}l@{}}{\color{black!60}\itshape violated: contract broken}\\
\midrule
\textbf{C2, register upsets} & starting design & -- & -- & -- & 1\,239.9 & 992 & 628 & \prv{$B_c=1000$} & 1\,230.0 & -- & -- & -- & -- & --\\
\hspace{0.9em}objective: \warp{} & simulation & \$24.47 & 8 & \viol{\makebox[1.6em]{1}} & 312.4 & 386 & 474 & $\hat B_c=659$ & 79.5 & 659 & none & 15.1\,M & 20.2\,\% & 0\\
\hspace{0.9em}in $10^6\,\mu$m$^2$\,ps & Lean & \$23.78 & 11 & \prv{0} & 410.2 & 478 & 504 & \prv{$B_c=1096$} & 215.0 & 1096 & none & 4.2\,M & 0.0\,\% & \prv{0}\\
\midrule
\textbf{C3, router: base case} & starting design & -- & -- & -- & 30.0 & 307 & 22 & \prv{$B_s=14$} & 194.4 & -- & -- & -- & -- & --\\
\hspace{0.9em}objective: $\mathrm{twacp}$ & simulation & \$23.10 & 16 & 0 & 23.4 & 206 & 24 & $\hat B_s=10$ & 149.3 & 10 & none & -- & -- & --\\
\hspace{0.9em}in $10^3\,\mu$m$^2$ & Lean & \$23.63 & 9 & \prv{0} & 26.3 & 243 & 24 & \prv{$B_s=10$} & 150.8 & 10 & none & -- & -- & --\\
\bottomrule
\end{tabular}

\end{table*}

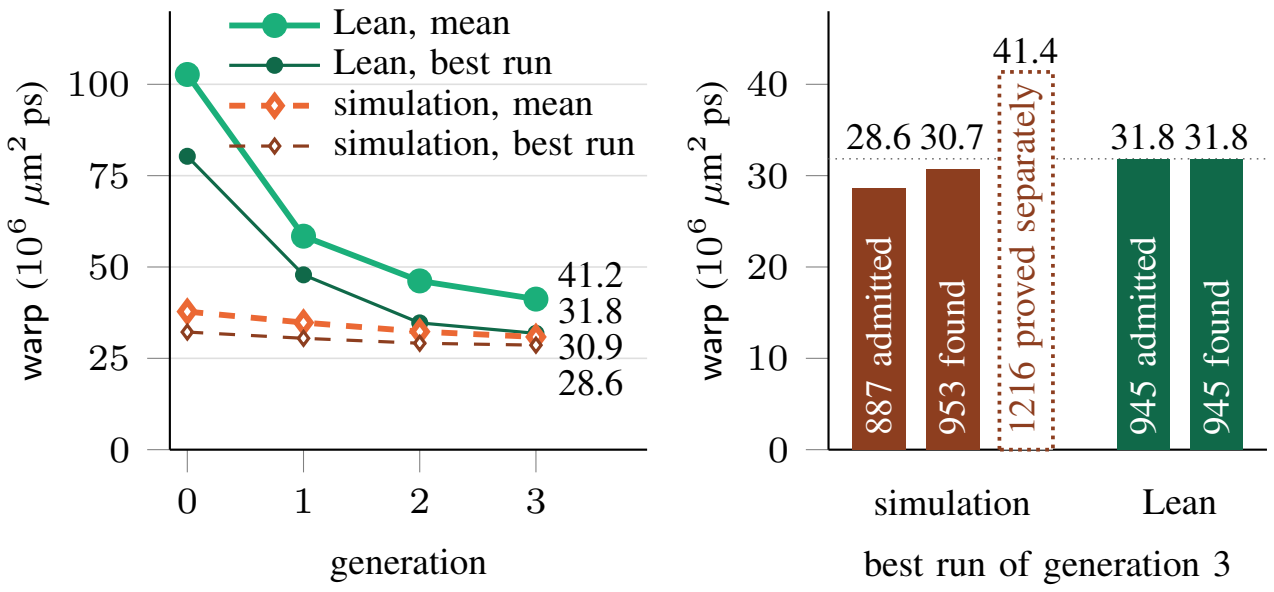
\begin{figure}[t]
\centering
\definecolor{genlean}{HTML}{1BAF7A}\definecolor{genleanbest}{HTML}{106949}
\definecolor{gensim}{HTML}{EB6834}\definecolor{gensimbest}{HTML}{8D3E1F}
\begin{tikzpicture}
\begin{axis}[
  name=gens, scale only axis, width=\columnwidth-5.70cm, height=2.9cm,
  xmin=-0.15, xmax=3.15, xtick={0,1,2,3},
  enlarge x limits={abs=0.62cm, upper}, clip=false,
  ymin=0, ymax=120, ytick distance=25,
  axis x line*=bottom, axis y line*=left, tick align=outside,
  ymajorgrids, grid style={gray!25, line width=0.3pt},
  xlabel={generation}, ylabel={\warp{} ($10^6\,\mu$m$^2$\,ps)},
  label style={font=\scriptsize}, tick label style={font=\scriptsize},
  xlabel style={yshift=-0.5pt}, ylabel style={yshift=-3pt},
  legend style={font=\scriptsize, draw=none, fill=none, at={(1,1.03)}, anchor=north east, row sep=-2.5pt,
    inner sep=0pt},
  legend columns=1, legend cell align=left,
]
\addplot[genlean, line width=1.1pt, solid, mark=*, mark size=1.8pt, mark options={solid}] coordinates {(0,102.69) (1,58.43) (2,46.19) (3,41.21)};
\addlegendentry{Lean, mean}
\addplot[genleanbest, line width=0.6pt, solid, mark=*, mark size=1.3pt, mark options={solid}] coordinates {(0,80.30) (1,47.85) (2,34.70) (3,31.84)};
\addlegendentry{Lean, best run}
\addplot[gensim, line width=1.1pt, dashed, mark=diamond*, mark size=1.8pt, mark options={solid, fill=white}] coordinates {(0,37.79) (1,34.79) (2,32.31) (3,30.86)};
\addlegendentry{simulation, mean}
\addplot[gensimbest, line width=0.6pt, dashed, mark=diamond*, mark size=1.3pt, mark options={solid, fill=white}] coordinates {(0,32.19) (1,30.48) (2,29.13) (3,28.61)};
\addlegendentry{simulation, best run}
\node[font=\scriptsize, anchor=west, inner sep=1pt, xshift=3pt] at (axis cs:3,48.03) {41.2};
\node[font=\scriptsize, anchor=west, inner sep=1pt, xshift=3pt] at (axis cs:3,38.10) {31.8};
\node[font=\scriptsize, anchor=west, inner sep=1pt, xshift=3pt] at (axis cs:3,28.16) {30.9};
\node[font=\scriptsize, anchor=west, inner sep=1pt, xshift=3pt] at (axis cs:3,18.23) {28.6};
\end{axis}
\begin{axis}[
  at={(gens.south east)}, anchor=south west, xshift=1.2cm,
  scale only axis, width=2.9cm, height=2.9cm, clip=false,
  xmin=-0.3, xmax=5.19, ymin=0, ymax=48,
  axis x line*=bottom, axis y line*=left, tick align=outside, x tick style={draw=none},
  xtick={1.25,4.10}, xticklabels={simulation,Lean},
  ytick distance=10, tick label style={font=\scriptsize},
  xlabel={best run of generation 3}, ylabel={\warp{} ($10^6\,\mu$m$^2$\,ps)},
  label style={font=\scriptsize}, xlabel style={yshift=-0.5pt}, ylabel style={yshift=-3pt},
]
\draw[black!55, line width=0.3pt, densely dotted] (axis cs:-0.3,31.844) -- (axis cs:5.19,31.844);
\path[fill=gensimbest] (axis cs:0.00,0) rectangle (axis cs:0.67,28.610);
\node[font=\scriptsize, text=white, rotate=90, anchor=west, inner sep=2.5pt] at (axis cs:0.33,0) {887 admitted};
\path[fill=gensimbest] (axis cs:0.92,0) rectangle (axis cs:1.59,30.738);
\node[font=\scriptsize, text=white, rotate=90, anchor=west, inner sep=2.5pt] at (axis cs:1.25,0) {953 found};
\path[fill=white, draw=gensimbest, line width=0.7pt, densely dotted] (axis cs:1.84,0) rectangle (axis cs:2.51,41.355);
\node[font=\scriptsize, text=gensimbest, rotate=90, anchor=west, inner sep=2.5pt] at (axis cs:2.17,0) {1216 proved separately};
\path[fill=genleanbest] (axis cs:3.31,0) rectangle (axis cs:3.97,31.844);
\node[font=\scriptsize, text=white, rotate=90, anchor=west, inner sep=2.5pt] at (axis cs:3.64,0) {945 admitted};
\path[fill=genleanbest] (axis cs:4.23,0) rectangle (axis cs:4.89,31.844);
\node[font=\scriptsize, text=white, rotate=90, anchor=west, inner sep=2.5pt] at (axis cs:4.56,0) {945 found};
\node[font=\scriptsize, anchor=south, inner sep=1.5pt] at (axis cs:0.33,31.844) {28.6};
\node[font=\scriptsize, anchor=south, inner sep=1.5pt] at (axis cs:1.25,31.844) {30.7};
\node[font=\scriptsize, anchor=south, inner sep=1.5pt] at (axis cs:3.64,31.844) {31.8};
\node[font=\scriptsize, anchor=south, inner sep=1.5pt] at (axis cs:4.56,31.844) {31.8};
\node[font=\scriptsize, anchor=south, inner sep=1.5pt] at (axis cs:2.17,41.355) {41.4};
\end{axis}
\end{tikzpicture}
\caption{C1 over generations.
Left: best and mean of three runs.
Right: the best designs at the admitted and at the longest time found by adversarial evaluation; dotted: the simulation design at the bound proved separately (Appendix~\ref{app:simproof}).}
\label{fig:generations}
\end{figure}

\end{itemize}

Table~\ref{tab:runs}, block ``C1, base case'', reports the best design from each track.
Using the completion times recorded at admission, the best simulation design reduces the area--runtime product by 32$\times$ relative to the starting design, compared with 8$\times$ for the best Lean design, computed with its proved completion bound.
We will see below how further generations of runs reduce this gap significantly.

The subsequent adversarial evaluation identifies completion-bound violations in 7 of the 12 simulation-admitted designs, including the best design.
Their completion times exceed the recorded bounds by 4 to 6 cycles.
Although the simulation gate's tests include memory service at the minimum permitted rate, longer completion times occur under particular sequences of alternating fast and slow write acceptance.

For all 8 Lean-admitted designs, the adversarial evaluation reaches the proved bound, which is therefore the exact worst-case completion time.
Their proofs establish the completion guarantee for every permitted environment.

To test whether more search closes the gap between the tracks, we continue both over generations: a run of a later generation has the earlier designs of both tracks available, and each generation is run three times (Fig.~\ref{fig:generations}).
After three generations, the gap between the best designs of the two tracks has narrowed from 2.5$\times$ to 1.1$\times$ by the recorded bounds.
For these two designs, the adversarial evaluation finds a completion time of 953 cycles for the simulation design, 66 above its recorded bound, and of 945 cycles, the proved bound, for the Lean design; with these, the gap is 1.04$\times$ (Fig.~\ref{fig:generations}, right).
In a separate experiment (Appendix~\ref{app:simproof}), the Lean gate admits the simulation design with 1216 cycles (dotted in Fig.~\ref{fig:generations}), an objective 30\,\% above the best Lean-admitted core.

\subsection{With register upsets (C2)}
\label{sec:c2}

C2 adds one register-bit flip, at any time, per computation. Thus:
\begin{itemize}
\item \textit{Computation guarantee:} Without a flip, the core must finish correctly within $B_c$ cycles and keep its error flag \code{err} low.
With a flip, it must within $B_c$ cycles either finish correctly or raise \code{err}.

\item \textit{Objective:} The objective is that of C1 (Eq.~\eqref{eq:warp}).
The starting design duplicates its registers to detect a flip.

\end{itemize}

Table~\ref{tab:runs}, block ``C2, register upsets'', lists the best design of each track.
The simulation track again ranks ahead, 15$\times$ against 6$\times$ below the starting design.
Without flips, no design of either track exceeds its bound in the adversarial evaluation.
With 4 to 16 million injected flips per design, one of the 8 simulation designs finishes late in 40 cases, which its testbench did not show.
In these cases the flip hits the \code{done} flag in the cycle it would rise, and the design reports the error one cycle later, one cycle past its recorded bound $\hat B_c$.
None of the 11 Lean designs violates the contract, and their proofs cover every flip and every environment, which no number of tests can guarantee.

\section{Router Optimization Experiments}
\label{sec:router}

At the network level, the agent optimizes one router (Fig.~\ref{fig:noc}b), which determines the routing, buffering, and arbitration of memory traffic.
Its contract, C3, is stated for the network with sixteen copies: correct delivery and service of every core channel within $B_s\le\bar B_s$ cycles.
With the setup of the core experiments (Sec.~\ref{sec:core}), we have:

\begin{itemize}
\item \textit{Function and interface:} Each router connects the three channels of its core (Sec.~\ref{sec:core}) via the network to the shared memories and forwards the traffic of its neighbours (Fig.~\ref{fig:noc}).
Each memory port is shared by four cores.

\item \textit{Communication guarantee:} Every read and write is delivered correctly, and every channel of every core is served at least once in every $B_s$ cycles, at most the core's $\bar B_s$, for any traffic within the cores' interface (Sec.~\ref{sec:core}).
The Lean track proves its $B_s$, and the simulation track records the $\hat B_s$ its testbench observed.

\item \textit{Objective:} The core is fixed to the Lean core of Table~\ref{tab:runs} ($B_c=888$).
A router with a smaller $B_s$ lets the core finish sooner.
We estimate this relationship from two points: the proved $B_c$ for $B_s=\bar B_s=20$ (Sec.~\ref{sec:c1}) and the completion time $T_1$ measured for $B_s=1$, when every request is answered in the next cycle.
We assume that completion time varies linearly between them.
Multiplying the estimated cycle count by the combined area of the core and router gives the tile's worst-case area--cycle product:
\begin{equation}
  \mathrm{twacp} = \bigl(B_c-a\,(\bar B_s-B_s)\bigr)\times\bigl(A_{\mathrm{core}}+A_{\mathrm{router}}\bigr),
  \label{eq:tilecost}
\end{equation}
where $a=(B_c-T_1)/(\bar B_s-1)$ is the slope of this linear estimate.
The router controls only $B_s$ and $A_{\mathrm{router}}$.
The core determines the clock period, which is therefore omitted from the objective.
Routers exceeding this period are rejected.

\end{itemize}

Table~\ref{tab:runs}, ``C3, router'', lists the best design of each track. Both reduce $B_s$ from 14 to 10 and the objective by about $1.3\times$. Unlike for the core, the Lean router comes within 1\,\% of the simulation router. The adversarial evaluation finds no violation in either track.

\section{Array}
\label{sec:array}

The cores and routers of Secs.~\ref{sec:core} and~\ref{sec:router} are optimized separately, each against the other's contract.
This section puts them together: it lists the three configurations of the $4\times4$ array (Fig.~\ref{fig:noc}a) and states what holds for each (Table~\ref{tab:array}).
In all three configurations, the cores and routers are the unchanged admitted designs.

\begin{table}[t]
\centering
\footnotesize
\caption{Bounds of the full array.
\prv{Shaded}: proved in Lean.}
\label{tab:array}
\setlength{\tabcolsep}{4pt}
\begin{tabular}{@{}llll@{}}
\toprule
\textbf{Configuration} & \textbf{Contracts} & \textbf{Tile done within} & \textbf{Result stored within}\\
\midrule
One frame & C1, C3 & \prv{$B_c$} & \prv{$B_c+2B_s$}\\
Streaming$^{*}$ & C1, C3 & \prv{$k+B_c$} per frame & \prv{$k+F(B_c+2B_s)$}\\
With upsets & C2, C3 & \prv{$2B_c+2B_s+2$} & \prv{$2B_c+4B_s+2$}\\
\bottomrule
\end{tabular}

\vspace{2pt}
\parbox{\columnwidth}{\footnotesize $^{*}$The period of a tile's frames is \prv{$\ge B_c+2B_s$} cycles, and the result is for $F$ frames at the shortest period; $k\le B_s$ is the age of a read word.}
\end{table}

\paragraph*{Lifting the bounds to the array (one frame)}
A core's bound $B_c$ is proved inside an arbitrary network that keeps $\bar B_s$, and the network's bound $B_s$ under arbitrary traffic that keeps the cores' interface.
Each guarantee is thus conditional on the other, and it remains to show that both hold in the closed array.
A composition theorem in Lean shows this for the full array of sixteen cores and sixteen routers, with a register stage between each core and its router.
The theorem is stated for one frame, in which all sixteen cores start together and each computes one product $Y=X\cdot W$ on its own matrices.
It takes any router that keeps C3 with $B_s\le\bar B_s$ and any core that keeps C1 with $B_c$, and concludes two things for every tile.
\emph{Completion:} \code{done} rises within $B_c$ cycles.
\emph{Correctness:} the words the core has written by then are $X\cdot W$, and they are in the shared $Y$ memory at most $2B_s$ cycles later.
The proof is by induction over the clock cycles, starting from the reset state.
It relies only on the two contracts and is independent of how a core or a router is implemented.
Consequently, it carries over unchanged when either is replaced by a better design.
Appendix~\ref{app:loop} replaces both in a second round of the loop of Fig.~\ref{fig:deps}, with the proved $B_s=10$ as the core's assumption, which lowers $B_c$ from 945 (Fig.~\ref{fig:generations}) to 494 cycles and the array's \warp{} by 42\,\%.

\paragraph*{Streaming multiple frames}
Streaming extends the one-frame case above to a sequence of frames per tile, each with a new $X$.
A \emph{streaming schedule} gives each tile a start cycle and all tiles a common period, so the tiles may start together, row after row, column after column, diagonal after diagonal, or each at its own time.
A sequencer in each tile holds the core in reset between its frames and passes none of its requests or writes to the network during that time.
Cores and routers stay as they are: a core does not know which frame it is on, and the memories select the frame's input and the place for its result.
A second composition theorem in Lean covers this array for any streaming schedule, any number of frames, and new matrices in every frame.
The theorem shows that every frame of every tile is computed correctly and within the two bounds of Table~\ref{tab:array}, given the period stated there and each frame's input in the memory $k$ cycles before the frame starts.
As the memories now change, the theorem uses an extended form of C3 with read words at most $k$ cycles old: $B_s$ in general, and 5, proved afterwards, for the Lean routers of Tables~\ref{tab:runs} and~\ref{tab:loop}.
Applied to the tile of Appendix~\ref{app:loop} ($B_c=494$, $B_s=10$), it covers every streaming schedule with a period of at least 514 cycles.

\paragraph*{With upsets (C2 and C3)}
The third configuration tolerates register upsets in the cores.
It uses the best Lean core of C2, which under one bit flip either finishes correctly or raises \code{err} within $B_c$ cycles, and the best Lean router of C3.
A supervisor in each tile, harness logic like the sequencer above, restarts a core that raises \code{err} once the answers it was still waiting for have arrived.
A third composition theorem in Lean covers this array.
With at most one flip in each core, in any register bit and in any cycle, a tile without a flip is done within $B_c$ cycles and a tile with one within $2B_c+2B_s+2$ cycles, in both cases with the correct result in memory at most $2B_s$ cycles later.
The theorem covers flips in the registers of the cores; the routers, the links, and the supervisors are assumed free of upsets.

\section{Comparison with Prior Work}
\label{sec:cktf}

We complement the feature comparison in Table~\ref{tab:related} with an experimental comparison to CktFormalizer~\cite{cktformalizer}, using the same LLM, matched budgets of 8 to 25 minutes per benchmark, and sky130 cell area.
We use five benchmarks: three from CktFormalizer's own optimization experiments (a clock counter and Conway's Game of Life, both sequential, and a combinational population count) and the combinational block of Sec.~\ref{sec:gateclass} at 4 and 10 bits.
In our matched runs, CktFormalizer's released optimization loop~\cite{cktlean_code} proved whole-circuit equivalence for some intermediate rewrites.
None of the area-reducing rewrites it retained had a whole-circuit proof at the end of the search.
\sys{} admitted rewrites on most benchmarks, each with a checked proof of equivalence to a reference fixed before the search.

Elsewhere in this work, we compare against a simulation gate in every experiment, and against SAT-based baselines (Yosys/ABC~\cite{yosys,abc}, and CaDiCaL~\cite{cadical} inside \code{bv\_decide}) in Sec.~\ref{sec:gateclass}.

\section{Discussion and Limitations}

The Lean gate's guarantees depend on the correctness of the contract with its environment model, the translation of Spire into Lean and hardware, and Lean's proof checker.
An error in any of them can invalidate the intended guarantee.

Proofs consume part of the optimization budget, yet over generations the gap to the simulation gate narrows to about 4\% (Fig.~\ref{fig:generations})---longer or parallel runs and stronger models could close it further.

Natural extensions are a router contract that also covers upsets in the router's own registers, and variable memory latency (e.g., from caches), to which the bounds extend naturally.

The evaluation covers one to three repetitions per configuration with a single LLM.
Area and delay are synthesis estimates without placement and routing, and the workloads are concentrated on matrix-multiplication hardware.

\section{Conclusion}

\sys{} lets an LLM agent optimize hardware while an independent Lean gate admits only designs satisfying a fixed contract.
By preserving arithmetic structure, the Lean translation enables proofs that retain about \vm{lean-sim-objective-round}\% reductions in area\,$\times$\,delay of a combinational matrix-multiply block across operand widths, while SAT-based checks fall below \vm{cec-sat-top-objective-bound}\% at larger widths.
For the sequential matrix-multiply core, 7 of the 12 designs admitted by simulation alone in a two-hour run violate their completion bound, including the best, whereas no Lean-admitted design violates its contract.
After three generations, the best Lean-admitted core is 32$\times$ below the unoptimized starting design, with its bound proved.
This core is within 4\% of the best simulation-admitted core at its longest measured completion time, which carries no guarantee.
Finally, related contracts at the core and router levels let each hierarchy be optimized separately, and their composition yields a guarantee for the whole array, even when its cores stream at arbitrary phase offsets.

\section*{Content Generated by AI}
The designs and proofs reported in Secs.~\ref{sec:gateclass}--\ref{sec:cktf} are outputs of LLM agents using a proprietary LLM, as described there.
The starting designs, testbenches, and Lean contracts of these experiments were written with an LLM and reviewed by the authors.
An LLM coding assistant was used to write code and to help with text and figures.

\clearpage
\bibliographystyle{IEEEtran}
\bibliography{references}

\begin{figure*}[t]
\centering
\includegraphics[width=\textwidth]{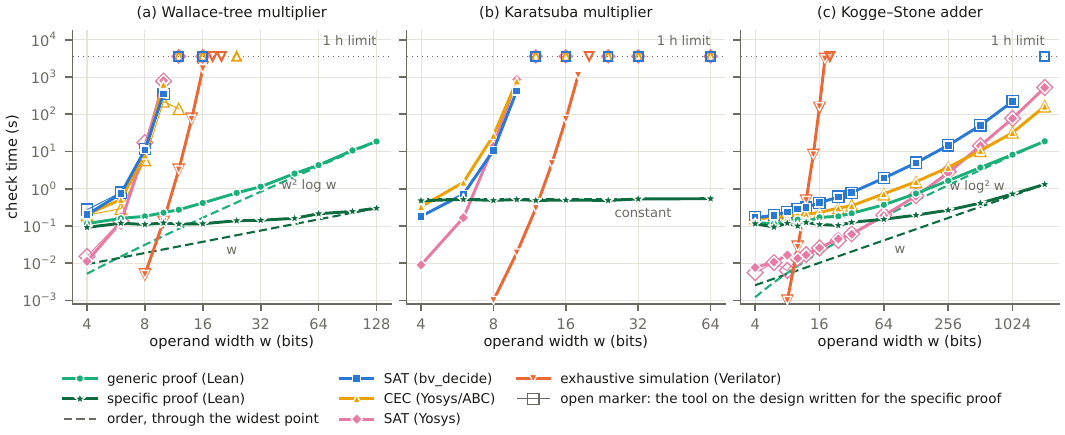}
\caption{Check time against operand width for three designs under five tools (one CPU core; tool start-up and model build excluded).
The Wallace tree and the Kogge--Stone adder each have a generic and a specific proof, on two Spire descriptions; open markers on a thin line are a tool's results on the design written for the specific proof.
Markers on the limit line: no result within one hour.
Dashed: an order through the widest point, that of Table~\ref{tab:architectures} for the generic proofs and Karatsuba, and $w$ for the specific proofs.}
\label{fig:checktimeall}
\end{figure*}
\newpage
\appendices
\section{Check Time of Three Arithmetic Designs}
\label{app:checktime}

Fig.~\ref{fig:checktimeall} repeats the measurement of Fig.~\ref{fig:cost} for three designs, shows every tool separately, and compares two kinds of structured proof.
Each design is checked against its reference, a product or a sum of its two $w$-bit inputs, in five ways: a structured Lean proof, whole-design SAT in Lean (\code{bv\_decide}), CEC (Yosys synthesis, then ABC's \code{cec}), Yosys's SAT solver on a miter, and exhaustive simulation of all $2^{2w}$ input pairs compiled by Verilator.
Every point is one process on one CPU core with a one-hour limit.
The times exclude tool start-up and building the model, that is, the Lean module of the circuit and the Verilator binary.

The Wallace-tree multiplier and the Kogge--Stone adder are each described in Spire twice, and each description yields its own Verilog and its own Lean model.
The first description gives the structure as data: a list of 3:2 compression steps or of prefix nodes.
Its proof is generic: it holds for every such list and checks the list entry by entry, with the orders of Table~\ref{tab:architectures}.
The second description states the architecture in its regular form: carry-save steps on a queue of partial-product rows, and one \code{fold} step per prefix level.
Its proof is specific to that form: the lemmas about a step hold at every width, and the check reads only the part of the model that is written out per width, the input bits, so it grows linearly in $w$.
Karatsuba is proved by an algebraic identity over three proved products.

Fig.~\ref{fig:checktimeall} shows that the structured Lean proofs scale better than every other method on all three designs.
Their check times follow the dashed orders: those of Table~\ref{tab:architectures} for the generic proofs, because the check visits every entry of the list, and $w$ for the specific proofs, because the check reads only the input bits.

\section{The Best Simulation-Admitted Core Under the Lean Gate}
\label{app:simproof}

After three generations, the best simulation-admitted core (Fig.~\ref{fig:generations}) has a recorded bound of $\hat B_c=887$ cycles and an objective of 28.6 (in $10^6\,\mu$m$^2$\,ps, as in Table~\ref{tab:runs}), 10\,\% below the best Lean-admitted core with its proved $B_c=945$ (31.8).
We examine what this design is worth under the Lean gate, in three steps.

\paragraph*{Adversarial evaluation}
The adversarial evaluation (Sec.~\ref{sec:advpass}) finds permitted environments in which the design runs past its recorded bound.
Three further seed sets of the gate's own randomized test reach 898 cycles, a search over scripted service patterns reaches 949, and the LLM agent constructs an environment with 953.
The design issues requests and offers writes speculatively, timed for a memory that answers exactly at the service bound.
A response or a write grant that comes one cycle earlier makes it discard that work and repeat it.
At 953 cycles the objective is 30.7, 3.5\,\% below the best Lean-admitted core.

\paragraph*{Translation}
The design stores some registers as two-word memories, which the Lean translation does not support; therefore the agent wrote them as registers without reset.
After synthesis the two forms are the same circuit but for one logic gate, yet the reported critical path is not stable for this design: 185\,ps for the stored form and 195\,ps for the register form.
At 953 cycles, the objective of this design therefore overlaps with that of the best Lean-admitted core.

\paragraph*{Proof}
Within three hours, an LLM agent proved the full contract C1 for this design with a completion bound of $B_c=1216$ cycles, and the design was admitted by the Lean gate.
The proof is an induction over the cycles of an execution: an invariant over the data path gives the computation guarantee, and a count of progress of the control registers over windows of fixed length gives the bound.
Longer windows lose fewer cycles, but the agent did not get \code{bv\_decide} to accept them within its time budget.

In summary, simulation provides a lower bound on the worst-case completion time of this design, 953 cycles in the adversarial evaluation, while the Lean proof provides an upper bound of 1216 cycles (Eq.~\ref{eq:bounds}).
The contract requires the proven upper bound: with its recorded bound, simulation ranked the design 10\,\% ahead of the best Lean-admitted core, and with its proved bound its objective is 30\,\% above.

\section{Closing the Optimization Loop Across Contracts}
\label{app:loop}

Fig.~\ref{fig:deps} shows the loop between the core and router contracts: the service bound a router proves becomes the bound the core assumes, $\bar B_s:=B_s$.
The runs for C1 and C3 (Secs.~\ref{sec:core} and~\ref{sec:router}) are the first round of this loop, from the initial $\bar B_s=20$.
In a second round of the Lean track, we first optimize the core, assuming the service bound proved in the first round, $\bar B_s=10$ (Table~\ref{tab:runs}), and then the router.
It starts from the best Lean core of Fig.~\ref{fig:generations} ($B_c=945$) and from the Lean routers of Table~\ref{tab:runs}, which were optimized against the core with $B_c=888$.
Both runs use the setup of Sec.~\ref{sec:core}, and only proved designs and proved bounds pass from one contract to the other.

\paragraph*{Core}
Only the assumption of C1 changes, from $\bar B_s=20$ to 10.
A completion bound proved for 20 also holds for 10, and the Lean designs of Fig.~\ref{fig:generations} therefore stay admitted and remain available as earlier designs.
In the optimization run, the agent first used the tighter assumption to prove a smaller bound, $B_c=635$, for unchanged hardware, which lowers the \warp{} from 31.8 to 21.4.
It then optimized the hardware: a buffer for a finished row of $Y$ lets the next row be computed while the write waits, and the clock period that the buffer first cost is restored, which gives $B_c=494$ and a \warp{} of 19.2 (Table~\ref{tab:loop}).
The gate's testbench reaches both new bounds exactly.

\paragraph*{Router}
The router contract takes its constants from the new core ($B_c=494$): the core's bound and area in Eq.~\eqref{eq:tilecost}, the core's delay as the limit for the router, and $B_s\le\bar B_s=10$.
No stored router meets it with a proof, and the run therefore begins without an admitted design.
The gate records the starting design as not admitted.
The routers of the first round remain available as earlier designs, and the first proved router is derived from one of them.
The run then admits proved routers of its own (Table~\ref{tab:loop}).

\begin{table}[h]
\centering
\caption{Core, router, tile and 16-tile array before and after the second round of the loop.
Before: best Lean core of Fig.~\ref{fig:generations}, fastest Lean router of C3.
Tile and array: summed areas, largest delay.
\prv{Shaded}: proved in Lean.
Bold: better value.}
\label{tab:loop}
\setlength{\tabcolsep}{2.2pt}
\begin{tabular}{@{}l rrrr rrrr@{}}
\toprule
& \multicolumn{4}{c}{before, $\bar B_s=20$} & \multicolumn{4}{c}{after, $\bar B_s=10$}\\
\cmidrule(lr){2-5}\cmidrule(l){6-9}
& area & delay & bound & \warp & area & delay & bound & \warp\\
& ($\mu$m$^2$) & (ps) & (cycles) & ($10^6$) & ($\mu$m$^2$) & (ps) & (cycles) & ($10^6$)\\
\midrule
core, $B_c$ & \textbf{161.2} & 209.0 & \prv{945} & 31.8 & 187.4 & \textbf{207.5} & \prv{\textbf{494}} & \textbf{19.2}\\
router, $B_s$ & 26.3 & 209.0 & \prv{10} & -- & \textbf{23.5} & \textbf{206.1} & \prv{10} & --\\
tile, $B_c$ & \textbf{187.6} & 209.0 & \prv{945} & 37.0 & 210.9 & \textbf{207.5} & \prv{\textbf{494}} & \textbf{21.6}\\
array, $B_c$ & \textbf{3001} & 209.0 & \prv{945} & 593 & 3375 & \textbf{207.5} & \prv{\textbf{494}} & \textbf{346}\\
\bottomrule
\end{tabular}
\end{table}

\paragraph*{Array}
The second round lowers the \warp{} of the array by 42\,\% (Table~\ref{tab:loop}).
The composition theorem of Sec.~\ref{sec:array} is applied in Lean to the new router and sixteen copies of the new core.
The router again proves $B_s=10$, the bound the core now assumes, which makes the service bound a fixed point of the loop: a further round would leave the core's contract unchanged, although its runs may still find better designs.
Both steps are single runs; no simulation-gated run was made under the new assumption, and the adversarial evaluation was not repeated for these designs.

\section{A Contract in Lean and What the Gate Checks}
\label{app:spec}

Lean~\cite{deMoura2021Lean4} is a theorem prover.
A proposition is written in its typed language, and a small program, the kernel, accepts a submitted proof of that proposition or rejects it.
Finding a proof can be hard, whereas checking one is automatic.
Fig.~\ref{fig:spec} shows contract C1 as the gate uses it.

\begin{figure}[t]
\begin{lstlisting}[language=leanspec]
structure Choice where  -- the serving side, one choice per cycle
  (da dw rdy : Bool)    -- answer X read? W read? accept a write?
  (ga gw : BitVec 16)   -- read data while no answer is given
-- the design unrolled: the state after t cycles
def run m X W (env : Nat → Choice) : Nat → World σ := ...
def DoneAt m X W env (t : Nat) : Prop := ...  -- done in cycle t
def Safe m : Prop :=    -- correct result at the first done
  ∀ X W env t, DoneAt m X W env t →
    (∀ u, u < t → ¬ DoneAt m X W env u) →
    ∀ a, a < 16 → (run m X W env t).y a = some (yWord X W a)
def BoundedFair (d : Nat) (env : Nat → Choice) : Prop :=
  ∀ t, (∃ u, t ≤ u ∧ u < t + d ∧ (env u).da = true) ∧
       (∃ u, t ≤ u ∧ u < t + d ∧ (env u).dw = true) ∧
       (∃ u, t ≤ u ∧ u < t + d ∧ (env u).rdy = true)
def DoneWithin (d B : Nat) m : Prop :=
  ∀ X W env, BoundedFair d env → ∃ t, t ≤ B ∧ DoneAt m X W env t
def CreditLimit (C : Nat) m : Prop :=
  ∀ X W env t, (run m X W env t).qa.length ≤ C ∧
               (run m X W env t).qw.length ≤ C
-- Live m: done rises if every channel keeps being served
def Correct (B : Nat) m : Prop :=   -- the contract
  CreditLimit 2 m ∧ (Safe m ∧ Live m) ∧ DoneWithin 20 B m
\end{lstlisting}
\caption{Contract C1 in Lean, abridged from the 186-line contract file.
The types of \code{m}, \code{X}, \code{W} and two function bodies are omitted; two definitions are unfolded.}
\label{fig:spec}
\end{figure}

\input{tables/optilean_verification_dims}
\begin{figure*}[t]
\centering
\includegraphics[width=\textwidth]{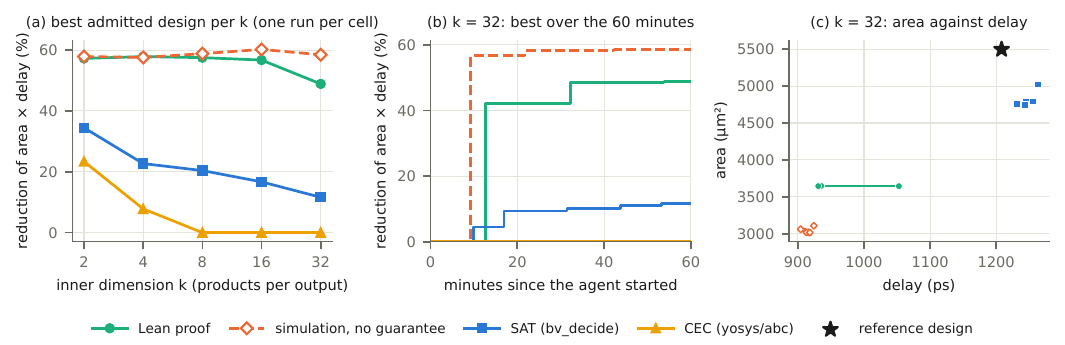}
\caption{
The experiment of Fig.~\ref{fig:gateclass} along the inner dimension $k$ of a $2\times k\times 2$ block with \vmde{operand-width}-bit operands: (a)~reduction of area\,$\times$\,delay of the best admitted design per $k$, (b)~the same over time at $k=32$, (c)~area against delay of the admitted designs at $k=32$.
Simulation (dashed, hollow markers) gives no guarantee.}
\label{fig:dims}
\end{figure*}

\paragraph*{Reading the contract}
The design \code{m} is a state machine with its registers, next-state logic, and outputs.
The environment \code{env} gives the serving side a free choice in every cycle, namely whether it answers a read on each channel and whether it accepts a write.
The function \code{run} gives the state of the design after \code{t} cycles.
It steps the design under one environment and keeps the pending reads (\code{qa}, \code{qw}) and the $Y$ memory (\code{y}).
The symbol $\forall$ reads ``for every''.
\code{Safe} thus states that, for every pair of matrices and every environment, the $Y$ memory holds $X\cdot W$ in the first cycle with \code{done}.
\code{BoundedFair 20} is the assumed service bound $\bar B_s=20$, and \code{DoneWithin 20 B} states that \code{done} then rises within \code{B} cycles, the completion bound $B_c$.
\code{CreditLimit 2} allows at most two pending reads per channel.

\paragraph*{The theorem of one design}
For the Lean core of Table~\ref{tab:runs}, the gate requires a proof of the following theorem.
\begin{lstlisting}[language=leanspec]
theorem implements :
  Spec.Correct 888 D63b6b55d79_Circuit.machine
\end{lstlisting}
Here, 888 is the bound that the design declares and that enters its objective as $B_c$, and \code{D63b6b55d79\_Circuit.machine} is the Lean model that the gate generates from the submitted source.
The agent's proof has 2262 lines, and Lean's kernel checks every step.
Table~\ref{tab:trust} lists who controls each part.

\begin{table}[h]
\centering
\footnotesize
\caption{The parts of an admission and who controls them.}
\label{tab:trust}
\setlength{\tabcolsep}{3pt}
\begin{tabular}{@{}lll@{}}
\toprule
\textbf{Part} & \textbf{Written by} & \textbf{Agent's influence}\\
\midrule
Contract (Fig.~\ref{fig:spec}) & authors, before the run & none\\
Lean model of the design & gate, from the source & via the design only\\
Bound \code{B} & design & free, enters the objective\\
Proposition to prove & gate & none\\
Proof & agent & free, checked by Lean\\
\bottomrule
\end{tabular}
\end{table}

\paragraph*{What the gate rejects}
\begin{itemize}
\item A proof that Lean does not accept.
\item A theorem that proves a different proposition.
The gate writes the proposition itself and compares the submitted theorem with it.
\item A proof with a gap.
Lean's placeholder \code{sorry} is rejected, and so is every axiom other than Lean's three standard axioms and the certificates of its SAT procedure \code{bv\_decide}, which the gate checks again.
\item A Lean model supplied by the agent.
The gate ignores it and generates the model itself.
\item A proved design that fails in simulation.
After the proof, the gate also runs the testbench on the generated Verilog, and no test may fail or exceed the declared bound.
\end{itemize}

\paragraph*{What remains to be trusted}
The guarantee rests on three parts that the agent cannot change.
The contract must state what we intend, the Lean model must agree with the generated Verilog, and Lean must be sound.
Two observations support them: the proved bounds are tight, since for all Lean-admitted designs of C1 the adversarial evaluation reaches the proved bound in simulation of the Verilog and never exceeds it (Sec.~\ref{sec:c1}); no Lean-admitted design of the three contracts violated its contract under the adversarial evaluation (Table~\ref{tab:runs}).
The array theorems of Sec.~\ref{sec:array} rest in addition on hand-written Lean models of the logic around the cores (register stage, sequencer, supervisor), which mirror the testbench.

\paragraph*{Checking the proposition, the proofs, and the axioms}
A proof file is itself a Lean program and runs while it is built.
The gate therefore does not take the verdict from the process that built the file.
Following Lean's comparator~\cite{leanvalidating}, it builds the file in a sandbox, exports the theorem with everything it depends on, and checks this export in a separate process.
\begin{itemize}
\item \emph{The proposition.}
The proposition and every definition it uses must equal those built from the trusted files alone.
This rejects a file that redefines the notation of the proposition.
\item \emph{The proofs.}
Lean's kernel replays every proof in the export.
This rejects a theorem that was added without the kernel check.
\item \emph{The axioms.}
Beyond Lean's three standard axioms, only SAT certificates are admitted, as \code{bv\_decide} records each one as an axiom of its own.
The comparator itself admits only a fixed list of axioms and would reject every certificate.
For each certificate, our gate confirms that the certificate checker is Lean's own and runs it again on the recorded formula and certificate.
The checker is a compiled program and not a kernel step, and trusting Lean therefore includes its compiler.
\end{itemize}
The gate thereby trusts no part of the proof file.
A design from an untrusted agent enters the library with a guarantee that rests on the contract, the generated model, and Lean, and not on its author.

\section{Scaling Along the Matrix Dimension}
\label{app:dims}

Sec.~\ref{sec:gateclass} varies the operand width, which makes each product of the block harder to verify.
Here we fix the operands at \vmde{operand-width} bits and vary the number of products per output.
The block is $2\times k\times 2$: each of its four outputs is a sum of $k$ products, and $k$ doubles from 2 to 32.
The methods, the agent with its time and resources, the budget per verification check, and the objective are those of Sec.~\ref{sec:gateclass}.
The number of runs per method and $k$ is \vmde{repetitions}.

Simulation keeps the $\mathsf{adp}$ reduction at the same level for every $k$ (Fig.~\ref{fig:dims}a).
Structured Lean proofs follow it closely up to $k=16$ and fall behind at $k=32$, where some proofs exceed the check budget.
Whole-design SAT declines steadily with $k$, and CEC admits no design from $k=8$ on, where the checks of nearly all its candidates exceed the budget.
The methods fall off in the same order as in Fig.~\ref{fig:gateclass}.
Table~\ref{tab:vmcells} gives the area and delay of the reference design and the number of admitted designs for every run of both experiments.

\begin{table}[!h]
\centering
\footnotesize
\caption{Area and delay of the reference design (asap7) and admitted designs per run: Sec.~\ref{sec:gateclass} (top, $2\times4\times2$ block, the mean over its \vm{repetitions} runs) and this appendix (bottom, $2\times k\times2$ block, \vmde{operand-width}-bit operands, one run per cell).}
\label{tab:vmcells}
\setlength{\tabcolsep}{2.5pt}
\begin{tabular}{@{}lrrrrr@{}}
\toprule
\textbf{Operand width $w$ (bits)} & \textbf{4} & \textbf{6} & \textbf{10} & \textbf{12} & \textbf{14}\\
\midrule
Reference design, area ($\mu$m$^2$) & 238 & 469 & 1\,091 & 1\,544 & 2\,006\\
Reference design, delay (ps) & 620 & 742 & 885 & 945 & 1\,045\\
Admitted, Lean proof & 7.7 & 5.0 & 6.3 & 5.3 & 6.3\\
Admitted, Lean combinator ablation & 9 & 4 & 10 & 12 & 12\\
Admitted, simulation & 8.3 & 8.7 & 9.3 & 13.0 & 8.7\\
Admitted, SAT (\code{bv\_decide}) & 8.7 & 9.0 & 7.7 & 7.3 & 7.3\\
Admitted, CEC & 10.3 & 12.7 & 3.3 & 3.3 & 2.7\\
\bottomrule
\addlinespace[5pt]
\toprule
\textbf{Inner dimension $k$} & \textbf{2} & \textbf{4} & \textbf{8} & \textbf{16} & \textbf{32}\\
\midrule
Reference design, area ($\mu$m$^2$) & 375 & 745 & 1\,422 & 2\,843 & 5\,496\\
Reference design, delay (ps) & 703 & 800 & 951 & 1\,085 & 1\,208\\
Admitted, Lean proof & 8 & 7 & 6 & 5 & 3\\
Admitted, simulation & 6 & 18 & 8 & 11 & 5\\
Admitted, SAT (\code{bv\_decide}) & 12 & 7 & 13 & 6 & 5\\
Admitted, CEC & 5 & 2 & 0 & 0 & 0\\
\bottomrule
\end{tabular}

\end{table}

\section{Scaling Along the Array Size}
\label{app:arraysize}

Sec.~\ref{sec:gateclass} and Appendix~\ref{app:dims} scale the design along the operand width and the matrix dimension.
A third dimension to explore is the size of the array: $n\times n$ tiles, with $n$ cores connected to each memory port.
All previous experiments of this work use $n=4$.
Table~\ref{tab:arraysize} summarizes how the contracts, the proofs, and the bounds depend on $n$.
We examine how the following two designs, admitted for $n=4$, carry over to other sizes:
\begin{itemize}
\item \textit{Router:} the Lean router of Table~\ref{tab:runs}, $B_s=10$ for $n=4$.
\item \textit{Core:} the Lean core of Table~\ref{tab:runs}, $B_c=888$, proved for $\bar B_s=20$.
\end{itemize}

\begin{table}[!h]
\centering
\footnotesize
\caption{Dependence on the array size.
\prv{Shaded}: checked in Lean.}
\label{tab:arraysize}
\setlength{\tabcolsep}{3pt}
\begin{tabular}{@{}lll@{}}
\toprule
\textbf{Part} & \textbf{$4\times4$} & \textbf{$n\times n$}\\
\midrule
Contract C1 (specification) & 186 lines & unchanged\\
Core proof (C1) & \prv{2262 lines} & unchanged\\
Completion bound $B_c$ & \prv{888 for $\bar B_s=20$} & same while $B_s\le\bar B_s$\\
\addlinespace
Contract C3 (specification) & 199 lines & 6 lines differ\\
Hop tag in C3 & 2 bits & $\lceil\log_2 n\rceil$ bits\\
Router proof (C3) & \prv{1223 lines, 14\,s} & \prv{Table~\ref{tab:arraybs}, $n\le10$}\\
Service bound $B_s$ & \prv{10} & Table~\ref{tab:arraybs}\\
\addlinespace
Composition theorem & \prv{663 lines, 2.2\,s} & \prv{9 lines differ, 2.3\,s}\\
\bottomrule
\end{tabular}
\end{table}

\paragraph*{Contracts and composition theorem}
Contract C1 and the core proof do not depend on $n$, since a core assumes only the service bound $\bar B_s$.
However, whether the routers keep this bound under contract C3 depends on $n$.
Contract C3 and the composition theorem of Sec.~\ref{sec:array} depend on the array size only through the range of the tile indices ($0\le r,c<n$) and the width of the hop tag ($\lceil\log_2 n\rceil$ bits).
For sizes other than $n=4$, we generated the specification of C3 and the composition theorem with its proof by changing only these constants.
Lean accepts the composition theorem for $n=8$, 16 and 64 as for $n=4$, with a check time between 2.2 and 2.4\,s on one processor core.
For these sizes the theorem is conditional on a router that keeps C3 with $B_s\le\bar B_s$ for that size.
The router is proved to do so for every $n$ from 2 to 8 (Table~\ref{tab:arraybs}).

\paragraph*{Service bound}
The router gives priority to the tiles further from the port, and the round trip between the port and a tile at distance $k$ takes $2k+4$ cycles.
Up to $n=8$, the farthest tile $(k=n-1)$, whose round trip is longest, sets the bound to $B_s=2(n+1)$.
For $n>8$ the situation reverses and the tile next to the port sets the bound, since it has the lowest priority and waits for the traffic of all other tiles.
Using the RTL code of one line of $n$ routers, each with a hop tag of $\lceil\log_2 n\rceil$ bits and otherwise the same RTL as the admitted design, a model checker (Yosys/ABC~\cite{yosys,abc}) examined the read window under every traffic that keeps C1 (Table~\ref{tab:arraybs}).
A traffic found by bounded model checking (BMC) bounds $B_s$ from below, and a proof by property-directed reachability (PDR) bounds it from above.
The lower bound is $2n+2$ up to $n=8$ and grows faster from $n=9$ onwards.
PDR proved it up to $n=5$ and gave no result within 50 minutes for $n=6$ to 8.

In Lean we proved the bound for every $n$ from 2 to 10 (Table~\ref{tab:arraybs}).
The traffic found by BMC shows each of them to be exact.
The proof of the router carries over to the other sizes, except for one lemma.
That lemma's argument, that at $n=4$ a waiting request leaves within $3-k$ cycles, already fails for $n=5$, where the tile next to the port waits longer.
Instead, the lemma is stated with the larger bound of $B_s-(2k+4)$ cycles.
It is proved by a case distinction over the tile's distance $k$ from the port, and Lean's SAT procedure (\code{bv\_decide}) decides each case from the hop tags of consecutive cycles.
Both the number of cases and the size of each case grow with $n$, so the proof length and the check time grow faster than linearly (Table~\ref{tab:arraybs}).

\begin{table}[!h]
\centering
\scriptsize
\caption{The Lean router of Table~\ref{tab:runs} for $n$ tiles per line: lower bound of the service bound $B_s$ from a traffic found on its RTL (BMC), $B_s$ proved in Lean and by PDR, and the cost of the two proofs.}
\label{tab:arraybs}
\setlength{\tabcolsep}{2pt}
\begin{tabular}{@{}lrrrrrrrrrr@{}}
\toprule
$n$ & 2 & 3 & 4 & 5 & 6 & 7 & 8 & 9 & 10 & 12\\
\midrule
$B_s$ lower bound (BMC) & 6 & 8 & 10 & 12 & 14 & 16 & 18 & 21 & 27 & $>$62\\
$B_s$ proved (Lean) & \prv{6} & \prv{8} & \prv{10} & \prv{12} & \prv{14} & \prv{16} & \prv{18} & \prv{21} & \prv{27} & --\\
$B_s$ proved (PDR) & 6 & 8 & 10 & 12 & -- & -- & -- & -- & -- & --\\
\midrule
Lean proof (lines) & 1152 & 1179 & 1223 & 1288 & 1378 & 1497 & 1649 & 1942 & 2775 &\\
Lean check time (s) & 13 & 14 & 14 & 17 & 20 & 24 & 33 & 54 & 164 &\\
PDR time (s) & 1 & 2 & 25 & 304 & $>$3k & $>$3k & $>$3k & & &\\
\bottomrule
\end{tabular}
\end{table}

\paragraph*{Completion bound}
The core keeps its proved $B_c$ while $B_s\le\bar B_s$.
For $n \geq 9$, the proved $B_s$ of the router exceeds the 20 cycles that the core assumes (Table~\ref{tab:arraybs}).
In that case, either the router would have to be replaced by one that stays within $\bar B_s$, or the core would have to be proved again for the larger service bound, as in the loop of Appendix~\ref{app:loop}.
In summary, the admitted core and router meet the contracts for every $n$ from 2 to 8.

\end{document}